# Conditions for the growth of high-quality Ti-Al-N films by atom-by-atom growth simulations

Hassan Ataalite*, Jiri Houska

*Department of Physics and NTIS - European Centre of Excellence,*
*University of West Bohemia in Pilsen, Univerzitni 8, 301 00 Pilsen, Czech Republic*

*corresponding author, email hataali@ntis.zcu.cz

## Abstract

Titanium aluminum nitride (Ti-Al-N) films are a suitable solution for protecting materials from corrosion and erosion. Crystalline (fcc) Ti-Al-N thin films are among the best films used for this purpose due to their high hardness and excellent oxidation resistance. However, these functional properties improve with increasing perfection of the crystalline structure. Here, the atom-by-atom growth of Ti-Al-N films has been reproduced by molecular dynamics simulations in a wide range of elemental compositions and energies and angles of incidence of arriving atoms. We focus on the optimum conditions for low-temperature (re)nucleation and uninterrupted growth of fcc rocksalt crystals (Ti-rich compositions) and wurtzite crystals (Al-rich compositions). We find particularly complex dependencies on the energy with multiple thresholds for individual atomic-scale processes, as well as dependencies of these threshold energies on the composition. The results help to define pathways for the preparation of technologically important Ti-Al-N of maximum quality under industry-friendly low-temperature conditions.

**Keywords:** Molecular dynamics, Growth simulations, TiAlN, Stress, Hard coating

## 1. Introduction

Titanium Aluminum Nitride (Ti-Al-N) coatings can be used for corrosion protection [1], a chemical process in which a material degrades through a series of oxidation reactions. In parallel to corrosion protection, one of their most important applications is protection against erosion, a physical process in which materials are progressively removed from surface by the impact of solid particles or fast-moving fluids [2]. For this reason, the aerospace industry, and aircraft in particular, demands engine components with high performance, greater efficiency, and extended service life. However, a critical issue is the wear of compressor and turbine blades, which are continuously exposed to high-velocity gas flows at elevated temperatures and to impinging solid particles, a phenomenon known as solid particle erosion (SPE) [2][3]. The benefits of Ti-Al-N thin films are well suited to these conditions due to their high hardness, good wear resistance and excellent oxidation resistance at elevated temperature. It is reported that the hardness of Ti-Al-N coatings increases with increasing Al content as long as the structure remains cubic (see next), e.g. up to 31.3-31.9 GPa (single-phase) or 34.4-34.7 GPa (after partial isostructural decomposition) for [4]. Similarly does the oxidation resistance [5] which can reach more than 600 °C.

In the context of varying Al or Ti content, Ti-Al-N coatings can be deposited over a wide compositional range with three possible phase constitutions: i) single-phase face-centered cubic (fcc), the mixing of the stable fcc TiN and the metastable fcc AlN, ii) single-phase wurtzite (w), the mixing of the metastable wurtzite TiN and the stable wurtzite AlN and iii) a dual-phase (mixture of fcc and wurtzite phase). Based on spinodal decomposition (isostructural segregation of the fcc rocksalt solid solution into coherent fcc TiN-rich and fcc AlN-rich domains) of Ti-Al-N [6], a supersaturated metastable fcc Ti-Al-N solid solution is preferred phase and most used in different applications due to a significant gain in performance in comparison to the unfavored w-AlN phase, which is known to deteriorate its mechanical properties (high hardness value of 33 GPa for low Al contents compared to low hardness value of 19 GPa for high Al contents [7]). Furthermore, previous studies have shown that the fcc Ti-Al-N (Al fraction on the metal sublattice is less than 0.7) exhibits outstanding wear and oxidation resistance and even show self-hardening at elevated temperatures [8][9].

Various thin film deposition techniques have been employed to fabricate Ti-Al-N thin films, including thermal chemical vapor deposition [10], arc deposition [11][12], direct current magnetron sputtering (DCMS) [7][13], hybrid DCMS and high power impulse magnetron sputtering (HiPIMS) [14] and high current pulsed electron beam [15]. These methods allow control over several parameters that directly affect the structure of Ti-Al-N thin films, namely the Ti/Al ratio in the particle flux, sputtering power (which determines particle energy and target ionization) [16][17], the substrate temperature [18][19] and the deposition angle [20]. However, it is difficult to optimize film performance in applications without an atomic-scale understanding of how these parameters, especially particle flux and particle energy, which control film crystallinity, relate to the microstructure of the films.

A detailed description of the film structure at the atomic scale can be provided by computer simulations, which also give access to information that is inaccessible experimentally. Classical molecular dynamics (MD) based on empirical interatomic potentials is a powerful method to directly reproduce the atom-by-atom thin film growth processes. Their significant advantage is a disentanglement of processes which happen in parallel in the experiment (crystal nucleation and crystal growth, impacts of atoms of various elements, impacts of atoms of various energies and deposition angles, etc.). MD simulations were successfully used to describe the growth of different categories of materials such as metallic, Cu-Zr [21], Cu-Zr-Al [22] or Cu-Zr-W [23], covalent, a-C [24], Si [25], SiC [26], ionic, $\alpha$-$Al_2O_3$ [27], $ZrO_2$ [28], MgO [29], or ZnO [30][31], and ceramics, TiN [32][33][34], GaN [35], or Ti-Al-C-N [36]. However, the growth of Ti-Al-N films has not yet been studied by MD simulations. The only partial exception [36] deals with a single Ti-Al-C-N composition under a limited range of process parameters (kinetic energy of the incident species and the substrate temperature, but not, e.g., the composition of the film-forming flux or the angle of incidence) and is not focused on the resulting crystal structure.

Thus, within the present work the atom-by-atom growth of Ti-Al-N thin films was reproduced by MD simulations in a wide range of process parameters. We investigate the effect of Ti content $x$, energy of arriving atoms $E$ and deposition angle $\theta$ on the structural and mechanical characteristics of $Ti_xAl_{50-x}N_{50}$ thin films. The main emphasis was laid on the identification of windows of conditions leading to low-temperature uninterrupted growth of high-quality single-phase fcc $Ti_xAl_{50-x}N_{50}$ films of various compositions, and on the investigation of phase transformation due to the replacement of Ti atoms by Al atoms. The crystal quality of films was quantified through short-range order (coordination numbers) and medium-range order (network ring statistics) analysis, and the results were related to stress behavior in context to study mechanical properties. Special attention is paid to nonmonotonic dependencies on the aforementioned parameters.

## 2. Computational methods

All simulations were performed by the LAMMPS software [37] and selected snapshots were visualized by the OVITO open-source tool [38]. The interatomic interactions were described using the Modified Embedded Atom Method (MEAM) potential, as parameterized by Almyras, Sangiovanni an Sarakinos [39]. The reliability of this potential has been proven by previous studies of thin films or a bulk materials including study the atomic structure of the different dislocation types, estimating Peierls stresses, and providing insights on the chemical bonding nature at the core of epitaxial growth of TiN (001) single crystal film [40]. Furthermore, this potential has been successfully utilized to study plasticity, phase transformations and fracture behavior of $Ti_xAl_{50-x}N_{50}$ alloy [41] and AlN/TiN superlattices [42], as well investigating nanoindentation-induced intermixing and deformation of TiN/AlN multilayers [43]. In addition, this potential can characterize Ti-Al-N ternary alloy interaction to control dislocation evolution, elastic-plastic transition, and phase transformation with martensitic shear characteristics [44]. That said, this interaction potential has not yet been used for modelling the atom-by-atom growth of ternary Ti-Al-N, which gives the present paper also a methodological importance.

The $Ti_xAl_{50-x}N$ films were grown on fcc TiN (111) template terminated by N atoms. This is consistent with the focus on the technologically important fcc solid solution and with our aim to identify growth conditions for it (not to be confused with an aim to, e.g., merely reproduce known thermodynamical preferences on an amorphous template). Furthermore, N-terminated TiN (111) surfaces are energetically stable more than Ti-terminated (111) surfaces [45]. The simulation cell was periodic in the horizontal directions, with a horizontal size of $45.09 \times 41.66$ $Å^2$ ($10 \times 11$ primitive cells) and contained 4320 atoms (2160 Ti + 2160 N) in 9 bilayers, each containing 480 atoms (240 Ti + 240 N). The template thickness was 22.09 Å (at a difference resulting from thermalization and surface reconstruction of only $\approx 4 \times 10^{-5}$ Å), and there was a 50 Å thick slab of vacuum above it. Two bottom monolayers (one Ti, one N) were supposed to be rigid and kept at 0

K to prevent any drifting due to momentum transfer from arriving atoms. The rest of the template constituted unfrozen isothermal region and was maintained at 300 K by Nosé-Hoover thermostat (NVT ensemble) with a thermostat damping time of 0.01 ps, which dissipates the kinetic energy of deposited atoms. The Verlet algorithm was used in all MD simulations with a time step of 0.0005 ps. The simulation protocol of atom-by-atom growth of $Ti_xAl_{50-x}N_{50}$ film was performed using a recursive algorithm which includes:

(i) 1 ps long “thermalization run” of the substrate (isothermal region) with canonical ensemble NVT at fixed temperature $T = 300$ K.

(ii) generation of 8 isolated atoms 10 Å above the surface, with a flux composition adaptively varied in order to achieve the desired $Ti_xAl_{50-x}N_{50}$ film composition, with atomic velocities corresponding to $E$ = 1-100 eV (range which is mostly sufficient to capture the information of interest) or 0.1-400 eV (range used in some figures for completeness).

(iii) 2 ps long “collisional run” at a fixed energy (microcanonical ensemble NVE) of film atoms (while the temperature of substrate atoms is still controlled at 300 K) to reach the equilibrium state through energy dissipation of collisions atoms without controlling temperature (this duration is sufficient to cool the thermal spike resulting from high $E$, while long time scale diffusion at the deposition temperature is beyond the scope of the present low-temperature simulations).

(iv) repeat the step (i) for all atoms (substrate + film), in order to reestablish the deposition temperature.

(v) removal of all resputtered (desorption or kicked out atoms from the film) and reflected atoms.

(vi) return to (ii).

The incident angle $\theta$ = 0-60° from normal was controlled by the angle between the velocities along negative x and negative z axis: $v_x = -v_0 \cos(\theta)$, $v_z = -v_0 \sin(\theta)$ and $v_y = 0$, where the total velocity $v_0 = \sqrt{(2E/m)}$ is given by the atomic mass $m$ of individual elements. Note that the geometry of the sputtering system and the (flat/profiled/tilted) substrate can arguably lead to the same non-zero $\theta$ for all elements (one of the subtopics below) or to different $\theta$ values for atoms of individual elements (not studied in the present paper).

In each simulation run, 8000 atoms arrived during 1000 loops of the recursive algorithm (8 atoms in each loop) corresponding to a thickness of ≈ 33 Å, or ≈27 monolayers (fully sufficient for the convergence of film characteristics). To reduce statistical noise and obtain smooth behavioral trends, simulation results were averaged over six runs based on different random initial horizontal coordinates of arriving atoms.

## 3. Results and discussion

The structure of this section follows the general fact that the crystal growth of $Ti_xAl_{50-x}N_{50}$ films depends not only on the energy of arriving atoms $E$ but also on their angle. For this purpose, the results are divided to two series: varied film composition $x$ and $E$ (at $\theta = 0°$) in Section 3.1 and varied $E$ and angle $\theta$ (at $x = 0$, 25 and 50) in Section 3.2. The results are presented in three ways: snapshots of the structures themselves (more of which can be found in Supplementary material), classical graphs (only selected data at the start of Section 3.1) and contour plots (all data).

### 3.1 Role of elemental composition and energy

Fig. 1 illustrates structural and morphological evolution of $Ti_xAl_{50-x}N_{50}$ thin films grown on TiN (111) template at energy of arriving atoms ranging from 1 to 100 eV and Ti content from 0 to 50%. In pure AlN (Fig. 1a, $x = 0$) and at low energies (1 and 2 eV), it can be seen that the film structure is amorphous due to restricted surface diffusion of Al adatoms, which do not have sufficient energy (complemented by relatively low momentum at a given energy, as they are light compared to Ti atoms) to break bonds and let the atoms rearrange into an ordered lattice. At medium-energies (5-40 eV), the films started to turn into crystalline structures (wurtzite crystal, whose preference by AlN is well reproduced by the interaction potential used even on the fcc template) as the Al atoms break random weak bonds and have enough energy for nucleation and rearrangement of atoms within the films. This crystallinity partially disordered due to high-energies (50-100 eV) of arriving atoms, leading to bond breaking processes also in crystalline structures. This is observable not only in terms of defect accumulation, but also in terms of desorption or resputtering (lower sticking coefficient and in turn films decreases).

When Ti atoms ($x = 5$) are incorporated into AlN films as shown in Fig. 1b, the amorphicity of film increases in the $E$ range of 1-30 eV. That is, Ti atoms damage the crystallinity in the medium-energy range, in part due to their high mass ($m_{Ti} \approx 2m_{Al}$) and in turn momentum. The low-temperature wurtzite formation (albeit accompanied by amorphous zones) is observable also in this case, but it is shifted to $E = 40$ eV. The high-energy bombardment (50-100 eV) promotes the defect formation, qualitatively similarly to pure AlN films. Fig. 1c shows that when Ti and Al content are equal ($x = 25$), the preferred structure changes from wurtzite (AlN-like) to fcc (TiN-like), and the energy window leading to high-quality crystals extends from 40 eV to 20 and 30 eV. Defect-rich or fully amorphous structures are still observed at low and high energies (1-10 and 50-100 eV), including traces of segregation to binary TiN and AlN at $E = 100$ eV.

However, the transition to Ti-rich composition ($x = 45$, Fig. 1d), i.e. a transition from processes such as nucleation and competitive growth to an epitaxial growth on fcc template, leads to a strong shift of the optimum energy window rather than to its further widening. On the one hand, the uninterrupted epitaxial growth of mostly dense and well-aligned fcc rocksalt phase occurs at low incidence energies of 1-2 eV (albeit a cost of lowered sticking coefficient at too low $E$, i.e. 2 eV is arguably optimum). On the other hand, unnecessarily high energies of $\geq 5$ eV, including the optimum $E$ window observed at lower $x$ values, lead to unnecessary accumulation of defects or even to gradual amorphization. Pure TiN ($x = 50$; Fig. 1e) exhibits the same optimum low-$E$ window of 1-2 eV, this time at even better fcc crystal quality. However, it can be seen that the improved crystallinity of TiN occurs not only in this low-$E$ window but also in another distinct medium-$E$ window around 20-30 eV. A case can be made that while the low-$E$ window is optimum for an uninterrupted growth (without renucleation), the medium-$E$ window is optimum for renucleation processes. This is a significant motivation for the more detailed quantified investigation presented next.

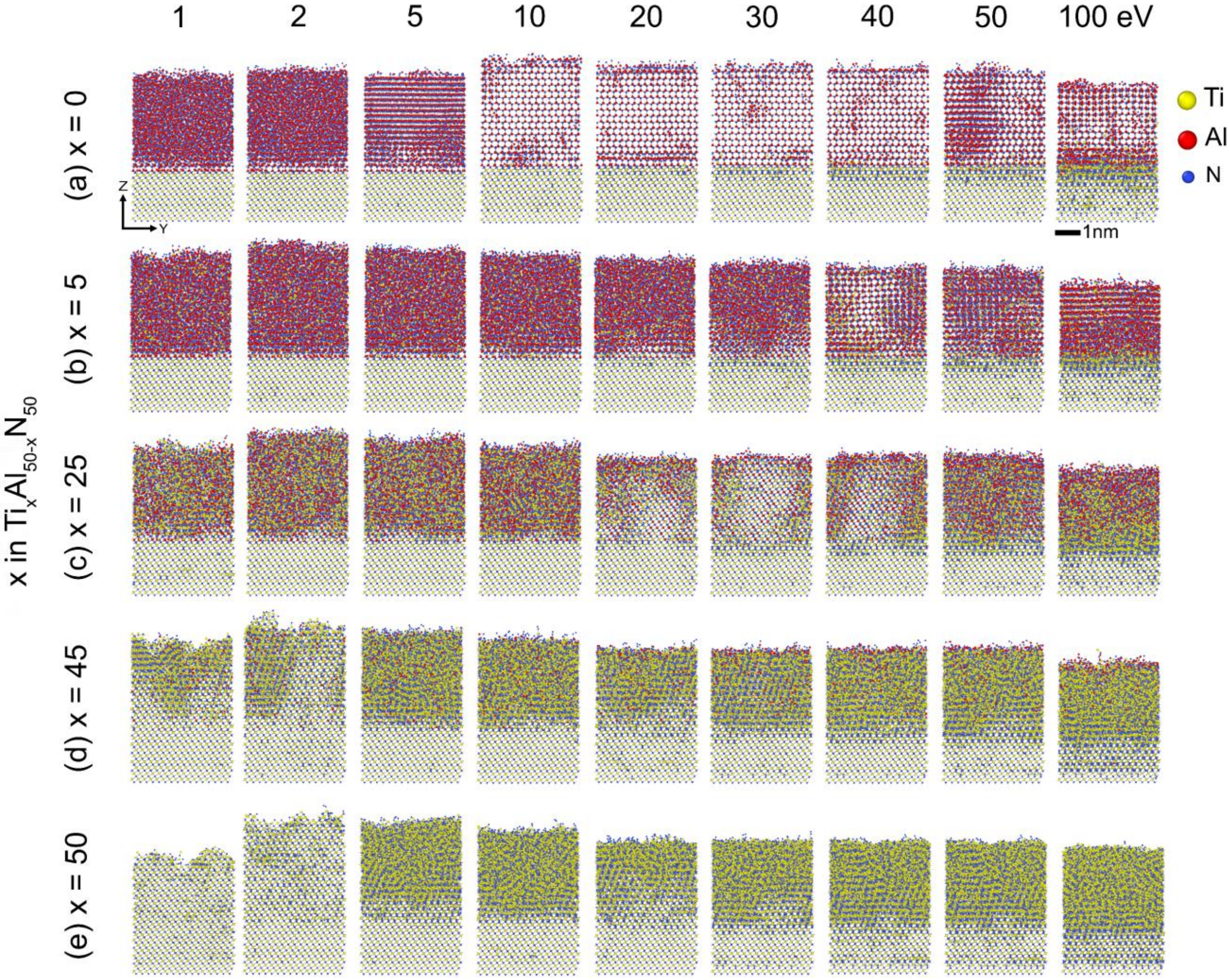

**Figure 1**. Snapshots of $Ti_xAl_{50-x}N_{50}$ structures of various compositions ($x$ = 0, 5, 25, 45 and 50 in panels (a) to (e), respectively), grown in a wide range of energies of arriving atoms ($E$ = 1-100 eV) at $T = 300$ K and $\theta = 0°$. Snapshots obtained at $E < 1$ eV and $E > 100$ eV are not presented due to low sticking coefficients. The template is TiN (111) (4.5×4.1×2.1 nm). Yellow balls are Ti atoms, red balls are Al atoms and blue balls are N atoms.

To study the crystal quality of $Ti_xAl_{50-x}N_{50}$ films at the atomic level, we use medium-range order in terms of shortest path (SP) network ring statistics [46]. The rings are made of bonds between nearest neigbors, identified using a cutoff distance of 2.5 Å. In the context of SP network ring statistics, crystal quality is quantified in terms of rings which have no shortcuts, i.e., contain the shortest path between any two atoms. The statistics obtained for films grown by simulations are compared with those characterizing the two relevant bulk crystal structures: fcc rocksalt (Ti-rich compositions) containing 3 rings of length 4 + 4 rings of length 6 per atom and wurtzite (Al-rich compositions) containing 2 rings of length 6 per atom. Perfectly crystalline films are not supposed to exhibit exactly these bulk numbers because of open surfaces, but they should approach them. Amorphous (and surface) structures exhibit also longer rings, mostly of length 8. The numbers of SP rings of length 4, 6 and 8 per atom are denoted $R_4$, $R_6$ and $R_8$ from now on.

In order to quantify the most important observations from Fig. 1, Fig. 2 shows the medium-range order of $Ti_xAl_{50-x}N_{50}$ thin films in the whole Ti content ($x$ = 0-50 with step of 5) at low and medium energy of arriving atoms $E$ = 2 eV and 30 eV. Note that the choice of these energy values is based on obtaining good crystal quality for at least some composition as observed in Fig 1. At the low energy of 2 eV both $R_4$ and $R_6$ monotonically increase with increasing Ti content, from 0.3 to 2.2 and from 1.1 to 2.5, respectively. The amorphous structure of AlN films shows low $R_6 = 1.1$, well below $R_6 = 2$ expected for perfect wurtzite. The subsequent increase of both $R_4$ and $R_6$ with increasing $x$ means that the amorphous structure transforms to the fcc phase with increasing Ti content (see the snapshots at 2 eV in Fig. 1). At the medium energy of 30 eV, pure AlN films already contain more rings of length 6 (1.9 per atom) than at 2 eV (1.1), approaching $R_6 = 2$ (perfect wurtzite), consistently with Fig. 1a. When incorporating Ti atoms from $x = 0$ through $x = 10$ to $x = 25$, both $R_4$ and $R_6$ increase up to their maximum values obtained for both quantities at $x = 25$, specifically from $R_4 = 0.05$ through $R_4 = 1.9$ to $R_4 = 2.3$ and from $R_6 = 1.9$ through $R_6 = 2.7$ to $R_6 = 3.0$. That said, the latter trend is not fully monotonic, as there is a local minimum (inset in Fig. 2b) $R_6 = 1.45$ at $x = 5$. This is a relatively "difficult to crystallize" composition where the number of Ti atoms is sufficient to disturb the wurtzite network but not yet sufficient to (re)nucleate the fcc crystals. The values $R_4 = 2.3$ and $R_6 = 3.0$, obtained at equal numbers of arriving Ti and Al atoms ($x = 25$), approach but are not equal to $R_4 = 3$ and $R_6 = 4$ for (perfect fcc), indicating, once again consistently with Fig. 1c, that the films formed exhibit good crystallinity even though some amorphous regions remain within. Beyond $x = 30$, the numbers of both rings decrease to $R_4 = 1.7$ and $R_6 = 2.2$ in pure TiN ($x = 50$), representing the defect formation and accumulation at an energy which is unnecessarily high for an epitaxial growth on the TiN template. At $x$ above 40 both $R_4$ and $R_6$ are actually lower at $E$ = 30 eV than at $E$ = 2 eV.

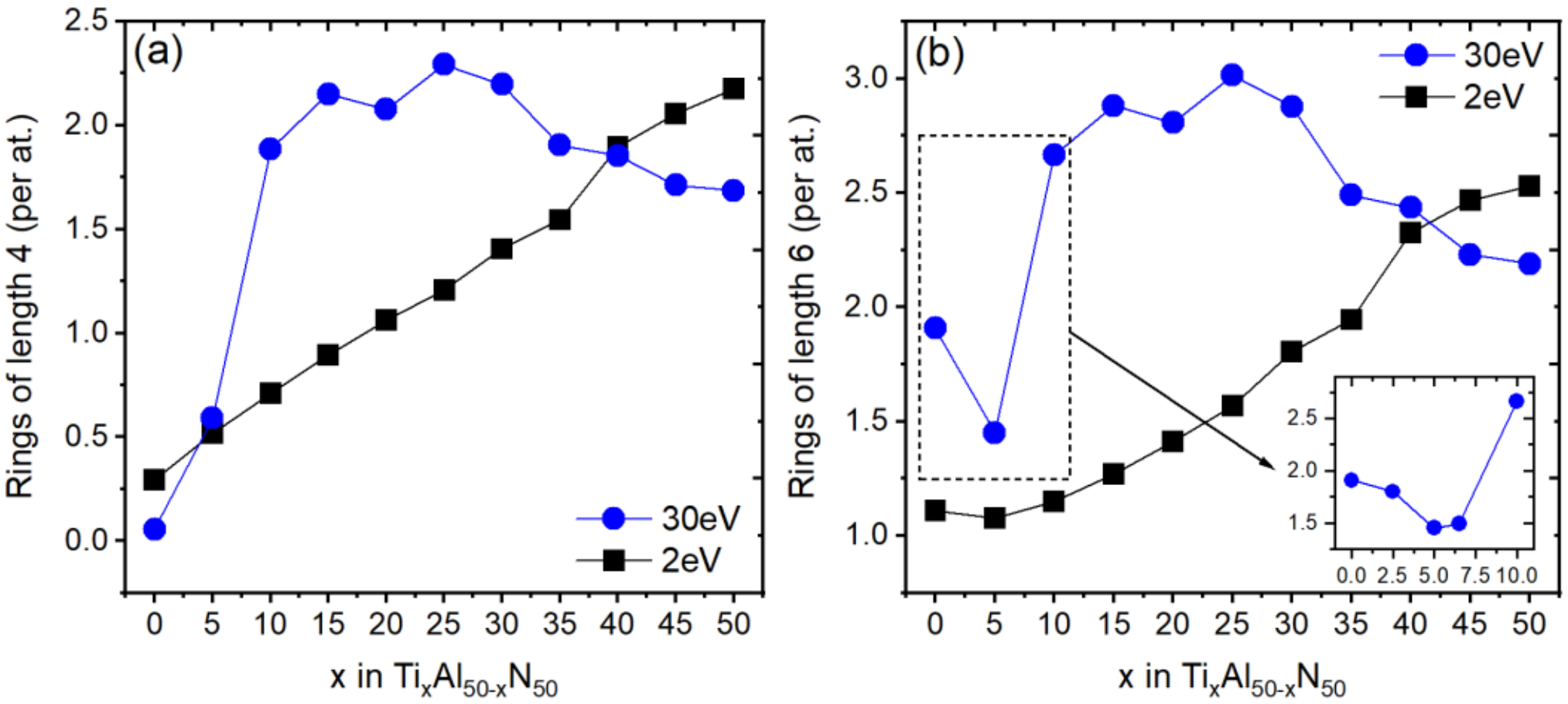

**Figure 2**. Number of network rings of length 4 ($R_4$; panel a) and 6 ($R_6$; panel b) at various $Ti_xAl_{50-x}N_{50}$ compositions ($x$ = 0-50), energies of arriving atoms $E$ = 2 eV (black squares) and 30 eV (blue circles), $T$ = 300 K and θ = 0°. The inset in panel b shows magnified narrow range around $x$ = 5. Perfect fcc rocksalt structure has $R_4$ = 3 and $R_6$ = 4 and perfect wurtzite has $R_6$ = 2.

Fig. 3 complements Fig. 2 by showing $R_4$ and $R_6$ as a function of smoothly varied energy of arriving atoms $E$ = 0.1-400 eV (not only at 2 and 30 eV considered in Fig. 2) for four different compositions: pure TiN ($x$ = 50), $Ti_{25}Al_{25}N_{50}$ ($x$ = 25), $Ti_{10}Al_{40}N_{50}$ ($x$ = 10) and pure AlN ($x$ = 0). In pure TiN films (Fig. 3a), both $R_4$ and $R_6$ exhibit two maxima: a global maximum at $E$ = 2 eV where $R_4$ = 2.2 and $R_6$ = 2.5, and local maximum at $E$ = 30 eV where $R_4$ = 1.7 and $R_6$ = 2.2. As pointed out above and visualized in Fig. 1e, this indicates optimum conditions for uninterrupted crystal growth at 2 eV, and optimum conditions for renucleation (albeit not necessarily leading to equal crystal quality at low $T$) at 30 eV. For the ternary compositions where fcc still dominates over wurtzite (in part due to the TiN template, at a cost of stress quantified below), namely $Ti_{25}Al_{25}N_{50}$ (Fig. 3b) and $Ti_{10}Al_{40}N_{50}$ (Fig. 3c), $R_4$ and $R_6$ exhibit only the medium-energy maxima at $E$ = 20-30 eV. Increasing $E$ in the low-energy range up to 10 eV leads only to a slow monotonic increase of both these quantities, supporting the statement above that while one can rely on the low-energy epitaxial growth of TiN, the crystallinity of these ternary compositions requires constant medium-energy defect healing or renucleation. In the case of AlN (Fig. 3d), $R_6$ increases from 0.6 at 0.1 eV to maximum values of ≈1.8-1.9 (at $R_4$ - as expected for wurtzite - down to 0.05) between 7 and 50 eV and then decreases to 0.95 at 200 eV. Note the easier low-temperature growth of wurtzite AlN (much wider optimum $E$ window) compared to fcc $Ti_xAl_{50-x}N_{50}$ (narrower optimum $E$ window).

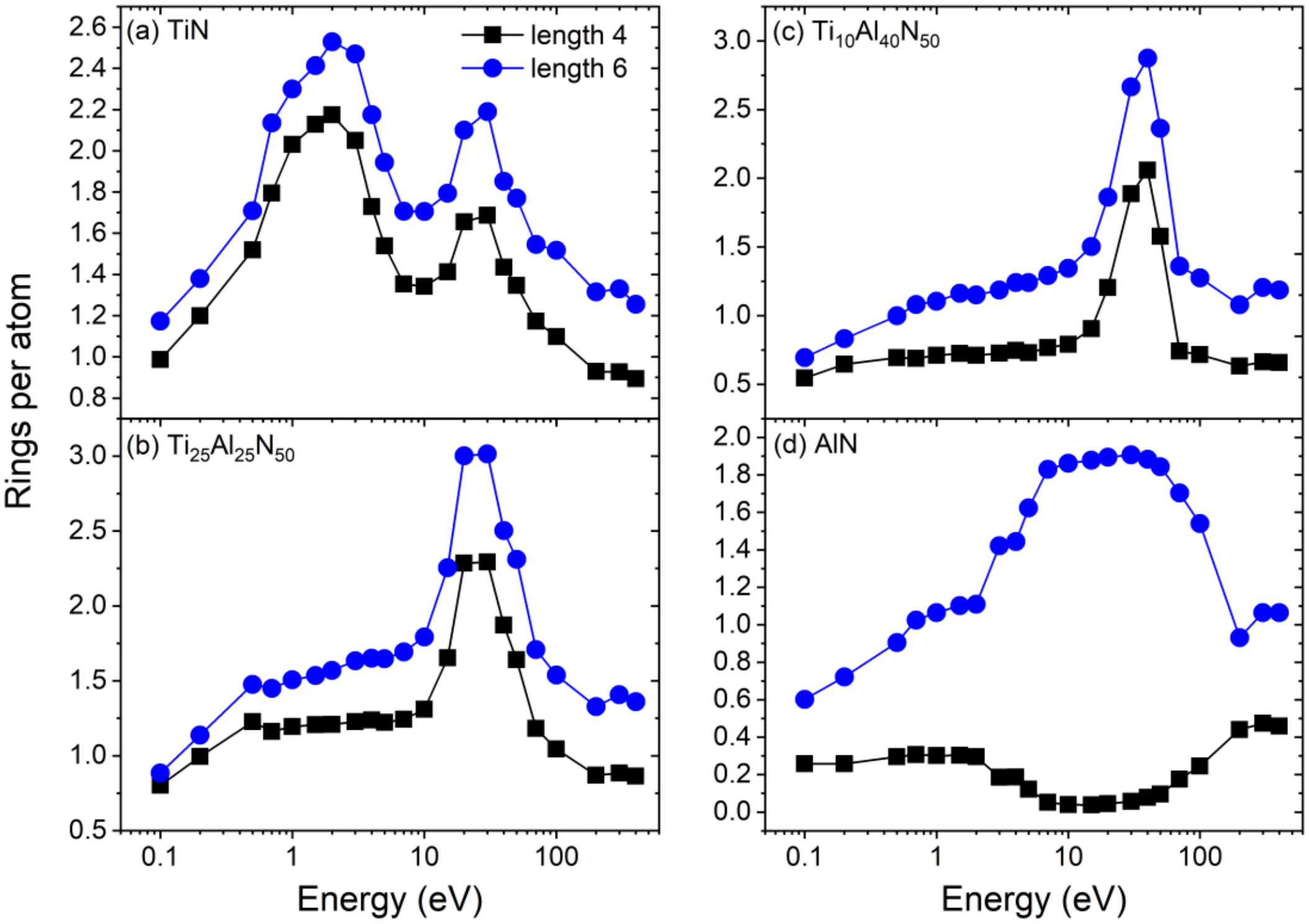

**Figure 3**. Number of network rings of length 4 ($R_4$; black squares) and 6 ($R_6$; blue circles) at various energies of arriving atoms ($E$ = 0.1-400 eV), $T$ = 300 K and $\theta = 0°$. Panels a, b, c and d represent pure TiN, $Ti_{25}Al_{25}N_{50}$, $Ti_{10}Al_{40}N_{50}$ and pure AlN, respectively. Perfect fcc rocksalt structure has $R_4 = 3$ and $R_6 = 4$ and perfect wurtzite has $R_6 = 2$.

The contour maps in Fig. 4 summarize the roles of $Ti_xAl_{50-x}N_{50}$ composition and energy of arriving atoms by showing $R_4$, $R_6$ and $R_8$ in a wide range of both $E$ = 0.1-400 eV and $x$ = 0-50, extending the trends discussed in all previous Figs. 1 to 3 across the whole composition range. Each map has its own color scale and indicates the optimum conditions for maximum crystallinity (rings of length 4 and 6) or amorphicity (rings of length 8). As shown in Figs. 4a-b, $R_4$ and $R_6$ reach their highest values (warm colors) in two zones of composition $x$ and energy $E$. The first zone is wide, from $x$ = 10 to $x$ = 40-45 and from $E$ = 20 eV to $E$ = 30-40 eV depending on the specific composition. The warmest (red) color in this range represents a strong driving force toward presence or even dominance of the fcc structure, guaranteed via the aforementioned defect healing and renucleation. The second zone is narrower, at low energy ($E$ = 1-3 eV), only for Ti-rich compositions ($x$ = 45-50), and its colder colors (particularly for $R_6$ in Fig. 4b) represent the fact that conditions optimized for epitaxial growth may constitute weaker guarantee of crystal quality than conditions optimized for defect healing and renucleation. Both zones have their tails of medium $R_4$ and $R_6$ values, e.g. toward $x$ = 50 in the former case. Finally, in Al-rich films ($x$ = 0-5), the green color in Fig. 4b ($R_6$ close to 2) indicates that the wurtzite structure dominates. Outside these two zones the numbers of rings of length 4 and 6 are lower (green to blue colors), indicating a more amorphous structure in the films. In this context, Fig. 4c shows $R_8$ which in this case characterizes lack of long-range order in an amorphous structure and which, indeed, exhibits high values (orange to red colors) outside the two zones identified above. This opposite trend further confirms that the aforementioned zones correspond to the most crystalline films, where the number of shorter rings of length 4 and 6 increases at the expense of rings of length 8. It should also be mentioned that the sticking coefficient of the arriving atoms at the lowest $E$ = 0.1-0.5 eV is very low, reducing the number of atoms incorporated into the films, i.e. these data are shown rather for completeness.

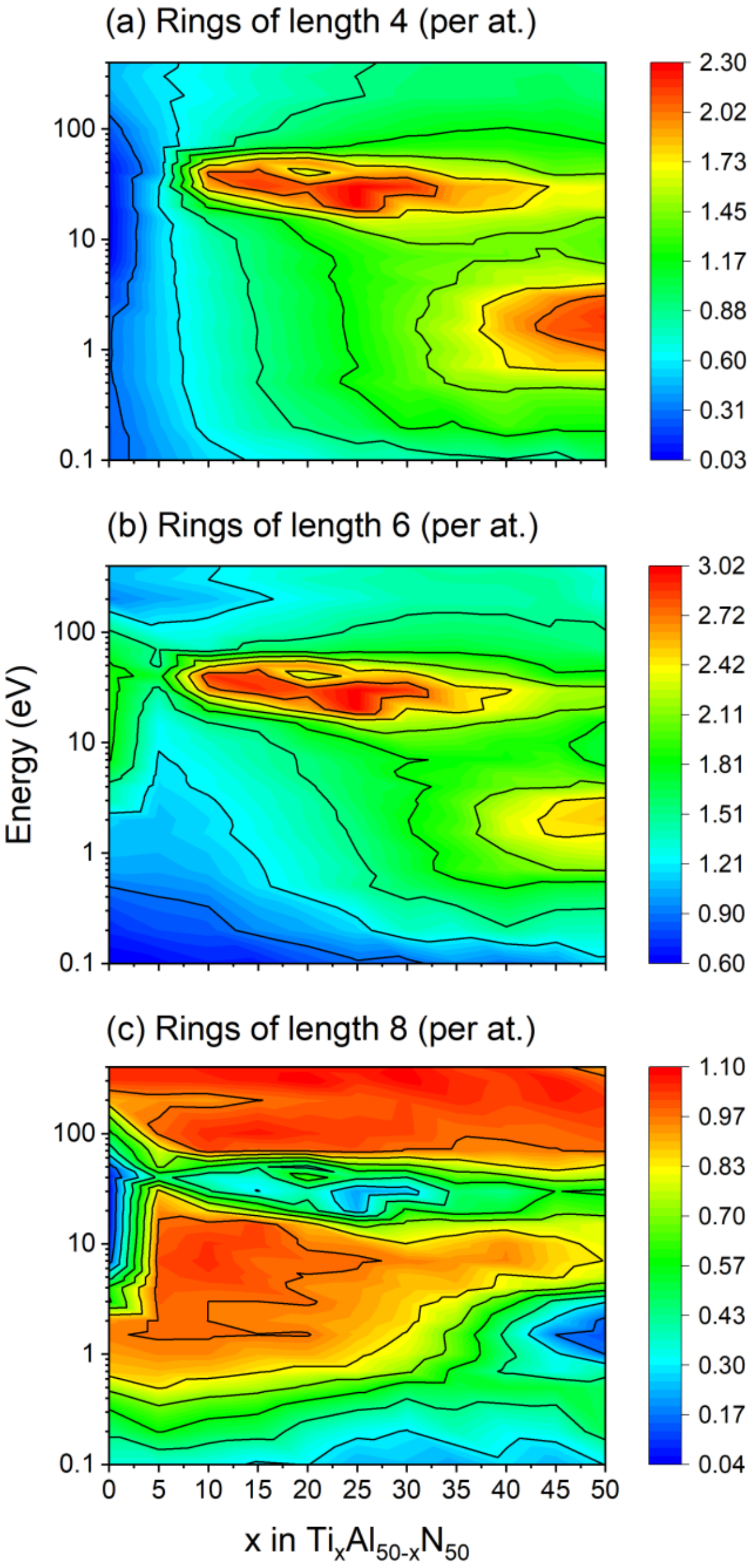

**Figure 4**. Number of network rings of length 4 ($R_4$; panel a), 6 ($R_6$; panel b) and 8 ($R_8$; panel c) at various $Ti_xAl_{50-x}N_{50}$ compositions ($x$ = 0-50) and energies of arriving atoms ($E$ = 0.1-400 eV), $T$ = 300 K and $\theta = 0°$. Perfect fcc rocksalt structure has $R_4 = 3$ and $R_6 = 4$, perfect wurtzite has $R_6 = 2$, $R_8$ indicates a disorder and numbers of longer rings were negligible.

The local structure of Ti-Al-N thin films was analyzed through the coordination number (number of nearest neighbors bonded to an atom), calculated using the aforementioned cutoff distance of 2.5 Å. Similarly to the medium-range order in terms of network ring statistics, the short-range order in terms of coordination number is also characteristic of each structure: in the fcc structure each atom has a coordination number of 6, while in the wurtzite structure it is 4 (see the networks in Fig. 9 below). The average coordination numbers of N, Ti and Al atoms in $Ti_xAl_{50-x}N_{50}$ films are shown at $E$ = 0.1-400 eV and $x$ = 0-50 (i.e. similarly to Fig. 4) in contour maps in Fig. 5. These maps confirm the trends discussed using the ring statistics and provide a new information about the type of defects leading to amorphization under suboptimum conditions. While Ti and Al atoms occupy the same sublattice in the perfect crystals, their coordination numbers in imperfect or amorphous structures are not the same. Let us recall that Ti and Al atoms prefer different coordinations in binary nitrides, with Ti octahedrally coordinated ($N_{Ti} = 6$) in the rocksalt structure and Al tetrahedrally coordinated ($N_{Al} = 4$) in the wurtzite structure. As a result, $N_{Ti}$ is high (≈5-5.8) over almost the whole map (orange to red color in Fig. 5a), so Ti exhibits predominantly octahedral environment for all $x$ and $E$, even after the amorphization. In contrast, $N_{Al}$ is close to 4 under most conditions (yellow color in Fig. 5b) and increases only when Al atoms are forced into octahedral sites of the fcc lattice. As N atoms bond predominantly with Ti and Al atoms rather than with each other, their coordination $N_N$ is not independent but follows the coordination of both cations. In Al-rich films ($x$ = 0-5), $N_N$ and $N_{Al}$ are close to 4 over almost the whole energy range, because Al atoms are tetrahedrally coordinated. The wurtzite structure therefore dominates, in agreement with $R_4$ and $R_6$. To put two examples: in the first optimum zone identified in Fig. 4 ($x$ = 10-45 at $E$ = 20-40 eV, leading to $R_4$ and $R_6$ at their maxima and $R_8$ at is minimum), $N_N$, $N_{Ti}$ and $N_{Al}$ reach their highest values (red color) of about 5.7, 5.8 and 5.3 respectively. This means that most Al atoms adopt the octahedral coordination like Ti atoms, close to the value of 6 expected for the fcc structure. In pure TiN ($x = 50$), $N_N$ is high (orange color in Fig. 5c) at $E$ = 2 eV and stays high at medium energies up to 100 eV. This agrees with the good nucleation at 2 eV and the renucleation at medium energy (≈30 eV) as found in Fig. 3a. Finally, for $E$ > 100 eV, $N_N$ decreases (green to yellow color in Fig. 5c) when $R_8$ increases, which indicates a more amorphous structure at high energy.

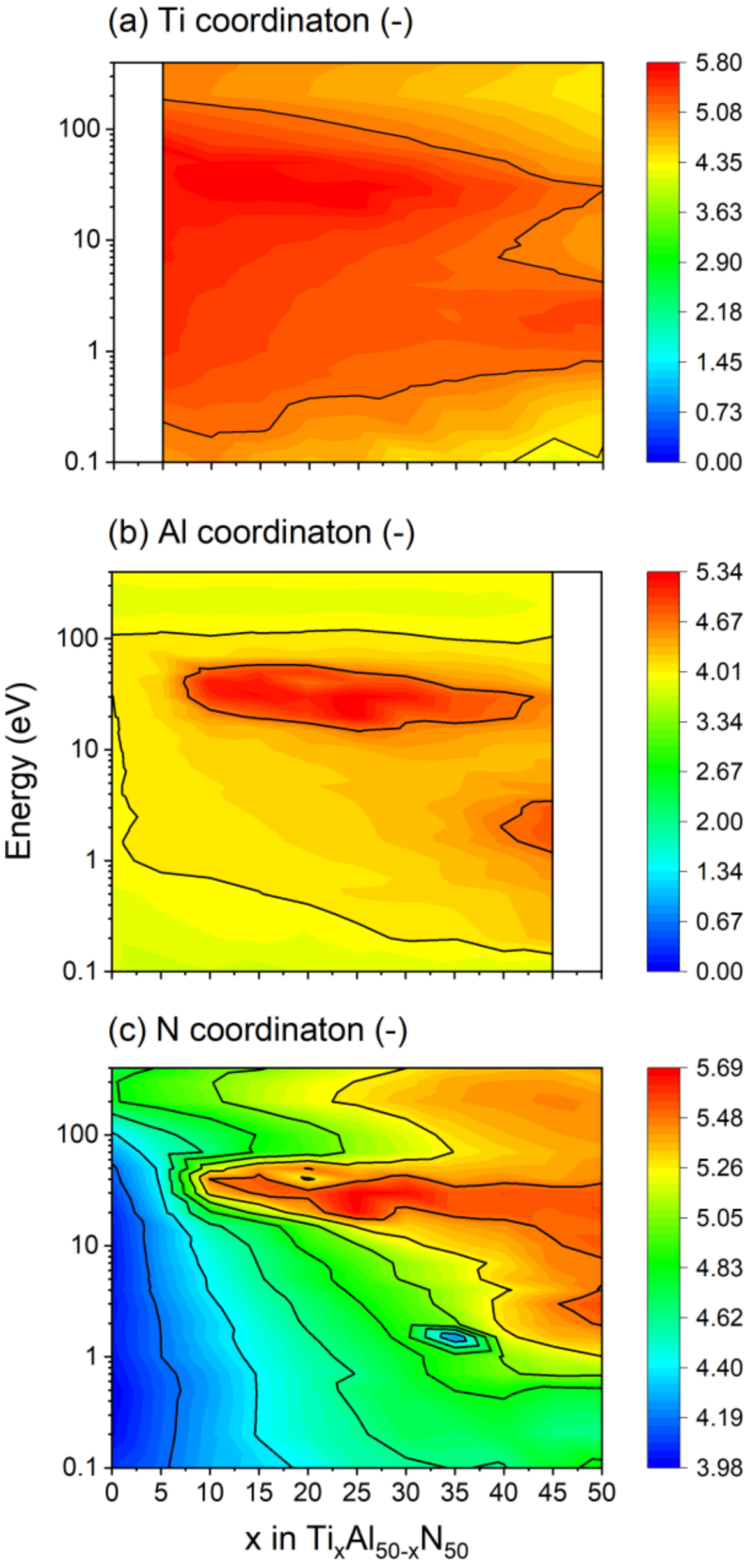

**Figure 5**. Average coordination number of Ti atoms (a; white bar represents pure AlN), Al atoms (b; white bar represents pure TiN) and N atoms (c) at various $Ti_xAl_{50-x}N_{50}$ compositions ($x$ = 0-50) and energies of arriving atoms ($E$ = 0.1-400 eV), $T$ = 300 K and $\theta = 0°$.

The internal stress (i) is an important quantity in itself, for evaluating the mechanical properties of films and, even more importantly in the present context, (ii) carries an information about material structure, in particular density and crystallinity. It was calculated by averaging the per-atom stress tensors, which include the contributions of the atomic kinetic energy and the interatomic forces, as explained in previous studies [47][48]. Fig. 6 shows the contour map of the stress in the films, once again as a function of both $E$ = 0.1-400 eV and $x$ = 0-50. At low energy ($E$

= 0.5-5 eV), the films grown at $x$ = 5-45 are under tensile, with a maximum (≈0.6 GPa) around $x$ = 25-40 and $E$ ≈ 1-2 eV. This correlates with minimum $N_N$ (≈4.6 at $x$ = 35 and $E$ ≈ 1.5 eV in Fig. 5c) and high $R_8$ (Fig. 4c), which collectively means that the films are less dense and partially amorphous. At medium energy ($E$ = 20-50 eV), the stress depends strongly on the composition. In pure AlN and Al-rich films ($x$ = 0-5), a strong compressive stress (down to ≈ -1.4 GPa) appears at $E$ ≈ 30 eV: arguably an energy sufficient for defect formation, but not yet defect relaxation, in the wurtzite crystals. In contrast, for $x$ = 10-15, a tensile maximum (≈0.6 GPa) appears at the same energy where the number of rings of length 4 and 6 increases sharply corresponding to the transition from the wurtzite to the rocksalt structure. For $x$ = 25-40, where the films are the most crystalline, the stress is only slightly compressive (≈ -0.2 to -0.3 GPa). In other words, the aforementioned zone of optimum conditions for defect healing and renucleation consists of two qualitatively different parts: at relatively low Ti contents, where the fcc solid solution is thermodynamically metastable with respect to wurtzite, the former structure has been grown on fcc TiN template at a cost of tensile stress, while at relatively high Ti contents, where the fcc solid solution is more stable than wurtzite, the crystals are more densified and the stress is compressive. Finally, for $E$ > 100 eV, the stress is slightly compressive (≈ -0.2 GPa) in the whole compositional range and it is consistent with the range where $R_8$ increases and $N_N$ decreases. Overall, the safest range for good expected mechanical properties at the low $T$ = 300 K is $x$ = 25-40 and $E$ = 20-40 eV due to the films combining the highest $R_4$ and $R_6$, the lowest $R_8$, coordination numbers close to the rocksalt values and a low compressive stress. This corresponds to dense and highly crystalline films with minimum defects (low internal stress), limiting cracking and delamination.

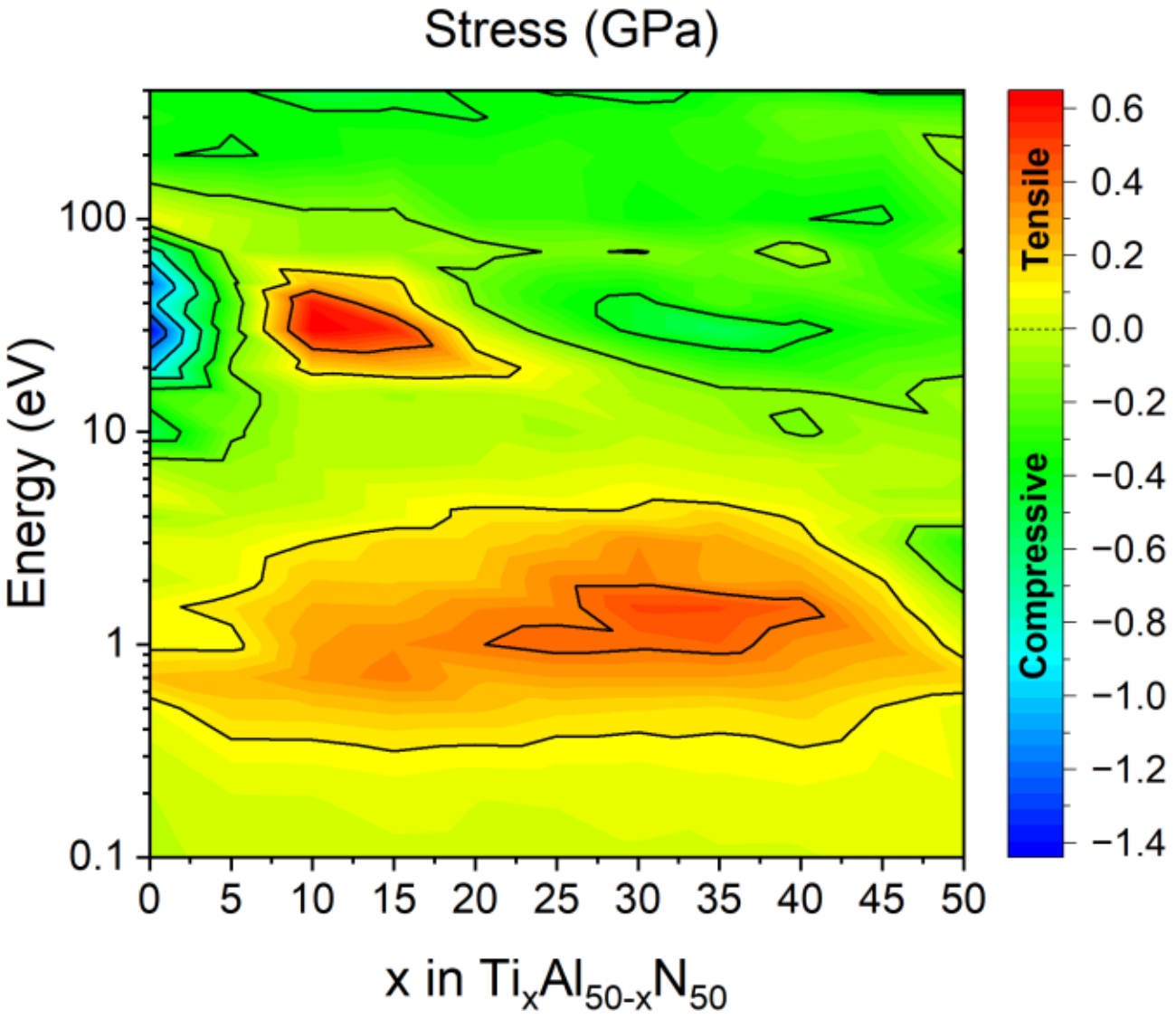

**Figure 6**. Calculated stress in $Ti_xAl_{50-x}N_{50}$ films at various compositions ($x$ = 0-50) and energies of arriving atoms ($E$ = 0.1-400 eV), $T$ = 300 K and θ = 0°. The color bar shows the tensile (positive values) and compressive (negative values) stress range.

## 3.2 Role of angle of incidence and energy

The deposition angle $\theta$ is an important factor in producing thin films with different structures, such as nanorods, helices and chevrons. These structures are used in different applications, such as energy storage, sensors and optical coatings [49][50]. In this part, we study the effect of the deposition angle on the structure of $Ti_xAl_{50-x}N$ films in the whole energy range, primarily for ternary $Ti_{25}Al_{25}N_{50}$ (snapshots in Fig. 7) but also for binary AlN and TiN (Supplementary Materials). The strategy is not only to quantify those film characteristics which are discussed above, but also to focus on those characteristics which are relevant only at enhanced $\theta$, namely sticking coefficient of arriving atoms and film roughness.

Fig. 7 shows cross-section snapshots of the $Ti_{25}Al_{25}N_{50}$ films deposited at different angles $\theta$ (0°, 20°, 40° and 60°) and different energies of arriving atoms $E$ (1-100 eV). At $\theta$ = 0° and 20°, it can be seen that the films are dense and homogeneous at all energies with a smooth surface. At low energy ($E$ = 1-10 eV), the films are thicker and mostly amorphous, while from $E$ = 20 to 40 eV they are thinner and the lattice planes are visible, which indicates a more crystalline structure. That is, the behavior identified in Section 3.1 at $\theta$ = 0° is preserved also at 20°. The shadowing effect starts from $\theta$ = 40°: the surface roughness increases, voids appear at $E$ = 1-2 eV, and the films become dense only from $E$ = 5 eV. The effect of the angle is the strongest at $\theta$ = 60°. At low energy ($E$ = 1-2 eV), nanorods form, separated by large voids, because the atoms arriving at an oblique angle shadow part of the surface, and their structure is mostly amorphous. These voids disappear with increasing energy, and the films are dense and continuous from $E$ = 10 eV. For all angles, the dense films with visible lattice planes appear at $E$ = 20-40 eV, which agrees with the range of the highest numbers of rings of length 4 and 6 found at normal incidence (Fig. 4). At $E$ = 100 eV, the films exhibit rough surface (consistent with the more amorphous structure found at high energy) and they are much thinner, demonstrating that the lowering of the sticking coefficient at too high $E$ is much more pronounced at enhanced $\theta$.

Fig. 7 is complemented by Figs. S1 and S2, showing clear differences between the behavior of the binary compositions. In AlN, the films grown at $\theta$ = 0-40° are amorphous at low energy ($E$ = 1-2 eV) and become crystalline from $E$ = 5-10 eV, with well-ordered lattice planes and only a few local defects up to $E$ = 50 eV. Inclined AlN nanorods - amorphous at $E$ = 1-2 eV, crystalline at $E$ = 5 eV - separated by voids are formed only at $\theta$ as high as 60°. In contrast, TiN films are crystalline already at low $E$ = 1 eV. With increasing energy, the top region of the TiN films becomes partly disordered at $E$ = 5-10 eV, and the order is recovered at $E$ = 20-40 eV, in agreement with the minimum and the two maxima of $R_4$ and $R_6$ (Fig. 3a). The most important new finding in the supplementary figures is that TiN exhibits stronger shadowing effect than AlN, with more voids at $\theta$ = 40° and a rougher surface at $\theta$ = 60°.

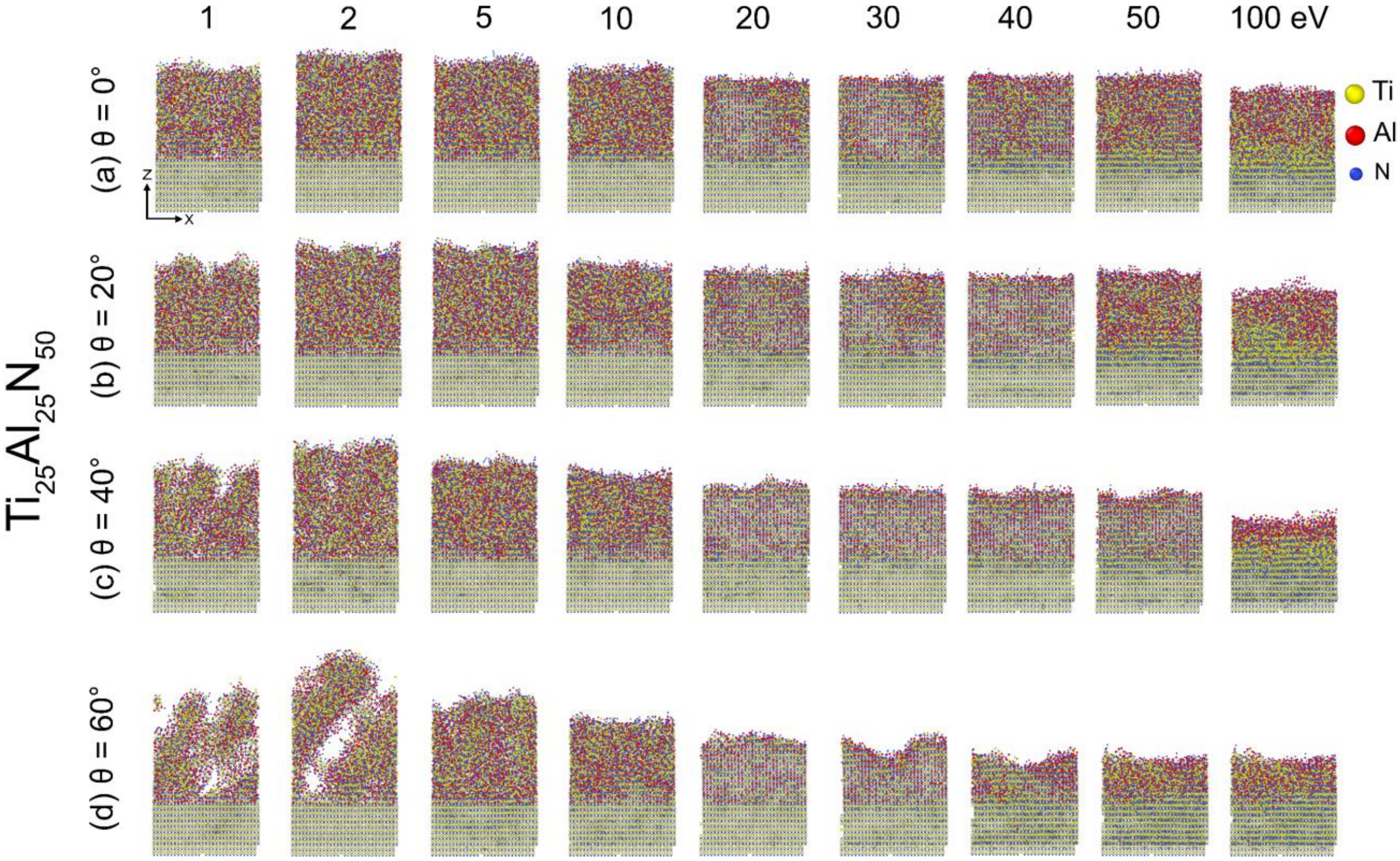

**Figure 7**. Snapshots of $Ti_{25}Al_{25}N_{50}$ structures grown at various deposition angles ($\theta$ = 0, 20, 40 and 60° in panels (a) to (d), respectively) and energies of arriving atoms ($E$ = 1- 100 eV) and $T$ = 300 K. The template is TiN (111) (4.5×4.1×2.1 nm). Yellow balls are Ti atoms, red balls are Al atoms and blue balls are N atoms.

Fig. 8 shows contour maps of the medium-range order in terms of $R_4$, $R_6$ and $R_8$ as a function of $\theta$ (0°, 20°, 40° and 60°) and $E$ (1-100 eV) for TiN, $Ti_{25}Al_{25}N_{50}$ and AlN. Despite the clear effect of $\theta$ on the morphology (Fig. 7), the qualitative phenomena exhibited by the ring statistics depend mainly on $E$, while the effect of $\theta$ is rather quantitative. In the case of TiN the optimum energy windows of 1-3 eV and 20-40 eV are visible at any $\theta$ (albeit at $R_4$ and $R_6$ still below the perfect bulk values). That said, increasing $\theta$ makes the former energy window less significant (converting it from global to local maximum) and the latter one more significant (converting it from local to global maximum). In other words, the recommended pathway for the uninterrupted growth of TiN utilizes the low-energy window (epitaxial growth in the narrow sense of the word) at close-to-normal angles, while it utilizes the medium-energy window (defect healing and renucleation) at larger angles, where the low-energy window is insufficient for densification (Fig. 7). In the case of $Ti_{25}Al_{25}N_{50}$, where the medium-energy window identified above as $E$ = 20-40 eV is the only one, this window is also visible at all angles, and it is also becoming more significant and wider ($E$ = 15-50 eV) with increasing $\theta$, up to a maximum achieved at $\theta$ = 30-50° ($R_4 \approx 2.4$ and $R_6 \approx 3.1$ respectively). Finally, the growth of AlN exhibits high $R_6 \approx 1.9$ over a wide range of $E$ = 7-50 eV and $\theta$ = 0-40°, accompanied by a low $R_4 \leq 0.47$) and minimum $R_8 \approx 0.03$, which corresponds to the crystalline films in Fig. S2.

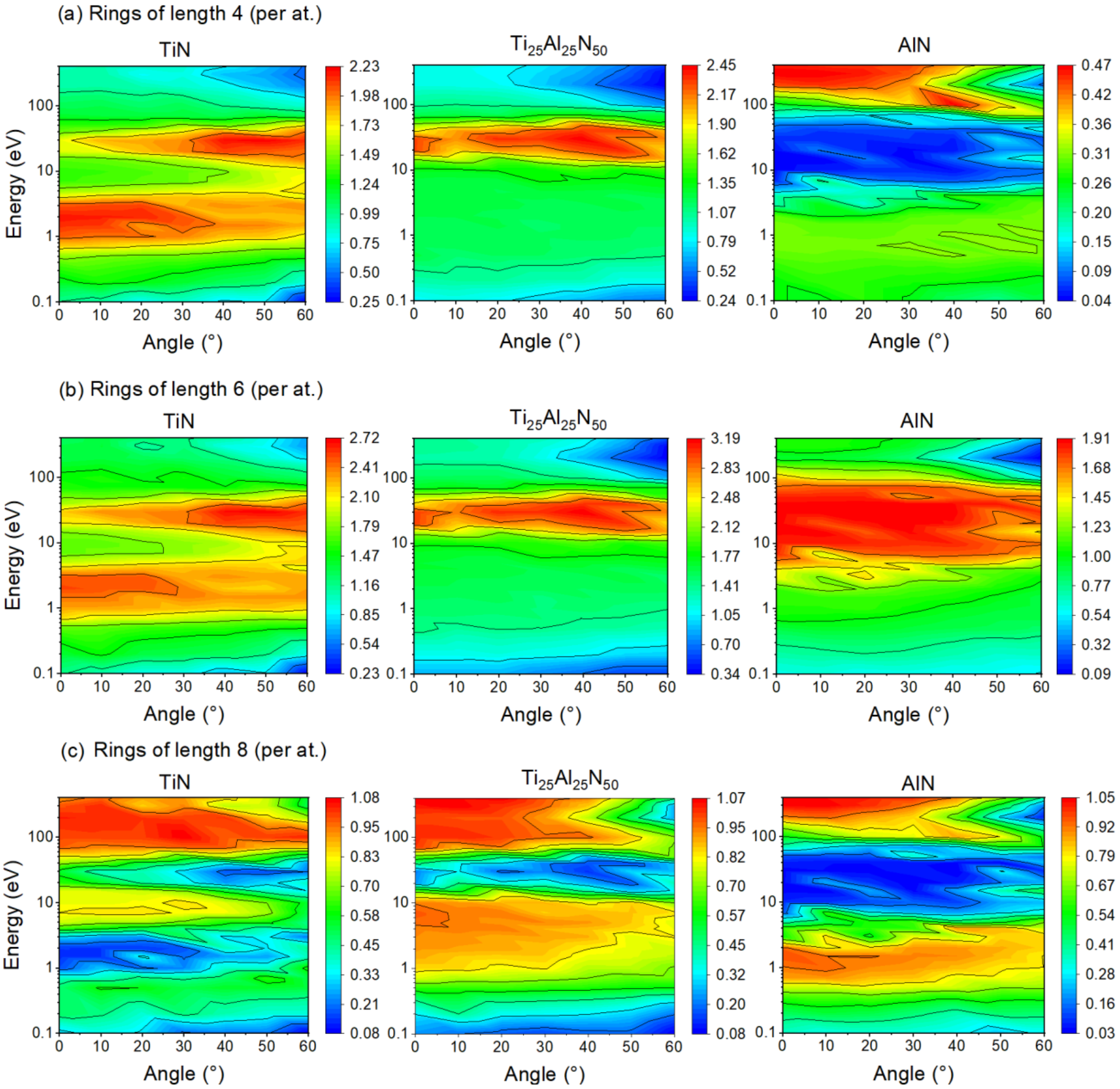

**Figure 8**. Number of network rings of length 4 ($R_4$; panel a), 6 ($R_6$; panel b) and 8 ($R_8$; panel c) in films of composition TiN, $Ti_{25}Al_{25}N_{50}$ and AlN (left, middle and right column, respectively) at various deposition angles ($\theta$ = 0-60°) and energies of arriving atoms ($E$ = 0.1-400 eV) and $T$ = 300 K. Perfect fcc rocksalt structure has $R_4 = 3$ and $R_6 = 4$, perfect wurtzite has $R_6 = 2$, $R_8$ indicates a disorder and numbers of longer rings were negligible.

Fig. 9 shows contour maps of the average coordination numbers of N, Ti and Al atoms in TiN, $Ti_{25}Al_{25}N_{50}$ and AlN as a function of $\theta$ and $E$. The presented evolution of the short-range order supports and pretty much confirms that of the long-range order in Fig. 8. As for the ring statistics, the coordination numbers depend mainly on $E$, while the effect of $\theta$ constitutes a quantitative correction. In TiN, $N_N$ and $N_{Ti}$ reach their highest values (≈5.7 and ≈5.4), close to the rocksalt value of 6, in the same two zones where $R_4$ and $R_6$ are the highest: $E$ = 1-3 eV for $\theta$ = 0-30° and $E$ = 20-40 eV for $\theta$ = 30-60°. In $Ti_{25}Al_{25}N_{50}$, $N_N$, $N_{Ti}$ and $N_{Al}$ are high at $E$ = 15-50 eV for all angles, with maxima of ≈5.7, ≈5.8 and ≈5.4, respectively, i.e. in the same energy window where $R_4$ and $R_6$ are at their maxima. Below $E$ = 10 eV, $N_{Al}$ stays close to 4 (≈3.7-4.0) while $N_{Ti}$ is higher (≈4.6-5.0), which means that Al prefers a tetrahedral environment and Ti an octahedral one in the amorphous films. In AlN, $N_{Al}$ is close to 4 (≈3.9-4.05) over a wide range of $E$ = 1-100 eV for $\theta \leq 40°$, and similarly for $N_N$, which corresponds to the wurtzite structure and agrees with high $R_6$ and low $R_4$ shown in Fig. 8.

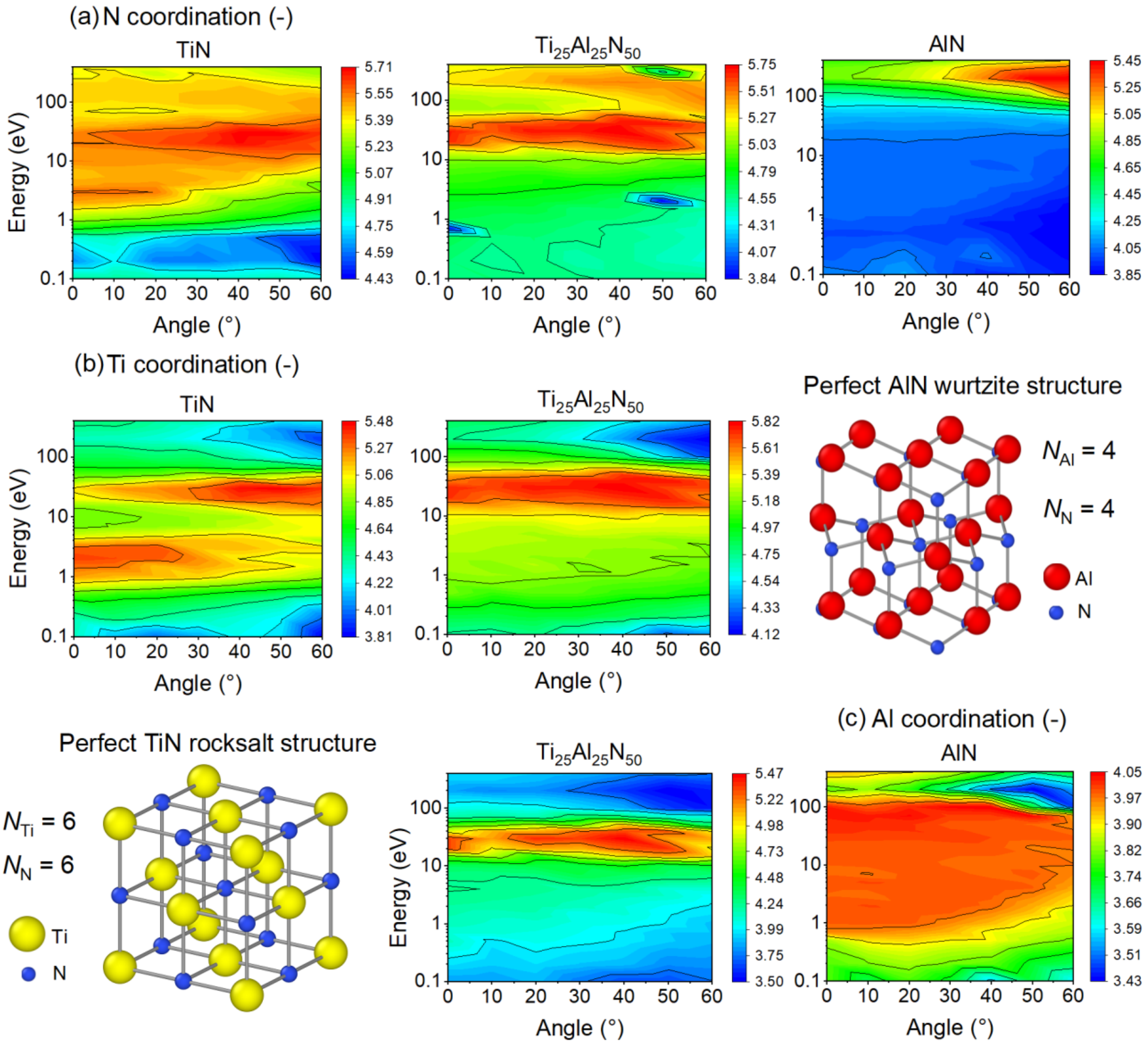

**Figure 9**. Average coordination number of N atoms (a), Ti atoms (b) and Al atoms (c) in films of composition TiN, $Ti_{25}Al_{25}N_{50}$ and AlN (left, middle and right column, respectively) at various deposition angles ($\theta$ = 0-60°) and energies of arriving atoms ($E$ = 0.1-400 eV) and $T$ = 300 K.

Fig. 10 shows contour maps of the stress in the films, once again for in TiN, $Ti_{25}Al_{25}N_{50}$ and AlN as a function of $\theta$ and $E$. As for the rings and the coordination numbers, the stress depends mainly on $E$, while the effect of $\theta$ is weaker. For all compositions, the films are under tensile stress at low energy ($E$ = 0.5-5 eV), with maxima of approximately 0.3 GPa for TiN ($\theta$ = 10-60°), 0.45 GPa for $Ti_{25}Al_{25}N_{50}$ ($\theta$ = 0-40°) and 0.2-0.3 GPa for AlN (all angles), in agreement with the stress map as a function of the composition (Fig. 6). At medium energy ($E$ = 20-60 eV), the stress becomes compressive for all compositions, with minima of approximately -0.9 GPa for TiN at $\theta$ = 30-45°, -0.4 GPa for $Ti_{25}Al_{25}N_{50}$ at $E$ = 50-100 eV and -1.2 GPa for AlN at $\theta$ = 0-10° and 40°. Collectively, these results show that in crystals which are stable with respect to the fcc $\leftrightarrow$ wurtzite transformation (not to be confused with Ti-poor fcc crystals under tensile stress; Fig. 5) the compressive stress appears under growth conditions where the films are most crystalline and dense according to Figs. 7-9. It is also worth to point out that ternary $Ti_{25}Al_{25}N_{50}$ exhibits the - by far - narrowest stress range (-0.5 to 0.47 GPa), compared to binary TiN (-0.9 to 0.35 GPa) and AlN (-1.4 to 0.3 GPa).

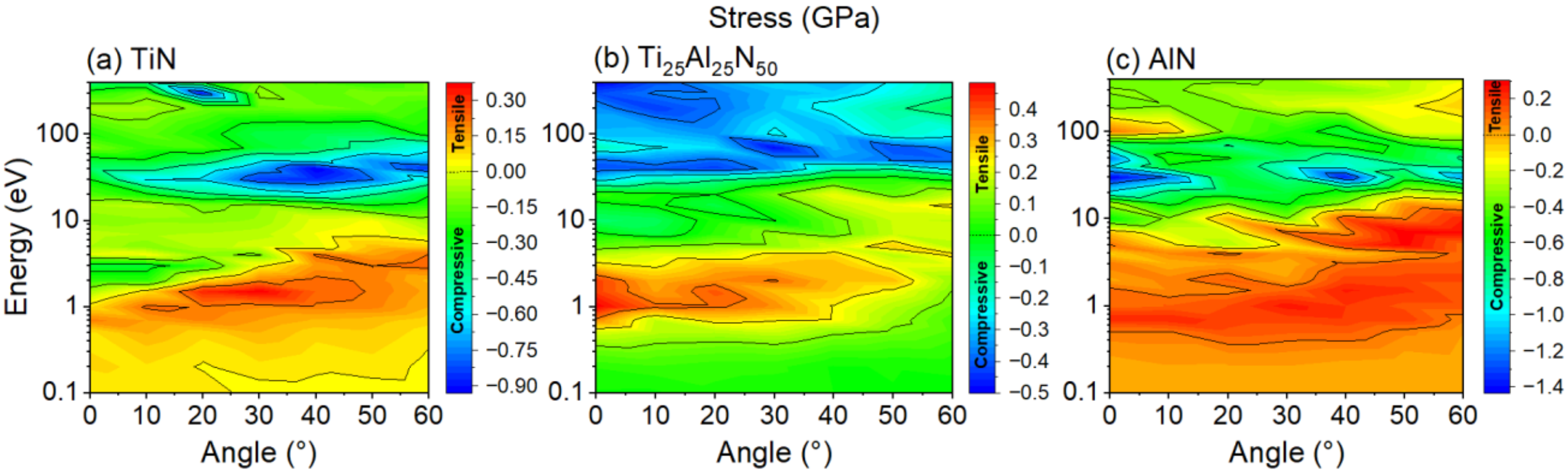

**Figure 10**. Calculated stress in films of composition TiN (a), $Ti_{25}Al_{25}N_{50}$ (b) and AlN (c) at various deposition angles ($\theta$ = 0-60°) and energies of arriving atoms ($E$ = 0.1-400 eV) and $T$ = 300 K. The color bar shows the tensile (positive values) and compressive (negative values) stress range.

# 4. Conclusion

The atom-by-atom growth of technologically important Ti-Al-N films on TiN template has been reproduced by molecular dynamics simulations in a wide range of elemental compositions and energies and angles of incidence of arriving atoms. Most importantly, optimum conditions for the low-temperature growth of fcc rocksalt crystals have been identified. The optimum conditions include two distinct energy windows, whose relative importance depends on the composition and angle of incidence. First, low energies of 1-3 eV allow uninterrupted epitaxial growth. This energy window is particularly relevant for Ti-rich compositions, and its relative importance decreases with increasing angle of incidence. Second, medium energies of 20-40 eV allow defect healing and renucleation. This energy window is particularly relevant for Ti-poor (but still fcc) compositions, and its relative importance increases with increasing angle of incidence, where the low energies are insufficient for densification. Quality of crystals which are stable with respect to the fcc $\leftrightarrow$ wurtzite transformation correlates with compressive stress (which however remains low), while fcc crystals with even lower Ti contents, metastable with respect to that transformation, have been grown at a cost of tensile stress. While we are not claiming that we have exhausted the present topic, the results are important for the preparation of maximum-quality Ti-Al-N-based coatings for various applications under industry-friendly low-temperature conditions.

# CRediT authorship contribution statement

**H. Ataalite**: Conceptualization, Methodology, Software, Investigation, Data curation, Visualization, Writing-original draft. **J. Houska**: Conceptualization, Methodology, Writing-review & editing.

# Acknowledgments

This work was supported by the project QM4ST, funded as project No. CZ.02.01.01/00/22_008/0004572 by P JAC, call Excellent Research. Computational resources were provided by the e-INFRA CZ Project (ID No. 90254), supported by the Ministry of Education, Youth and Sports of the Czech Republic.